\documentclass[reprint,aps,prl,10pt,superscriptaddress,amsmath,amssymb,floatfix]{revtex4-2}

\usepackage{amsmath,amssymb,bm,graphicx}

\usepackage{upgreek}
\usepackage[caption=false]{subfig}

\begin{document}

\title{Spectroscopy of an inner-shell clock transition in ytterbium-171 with 27 Hz accuracy}
\author{Akio Kawasaki}
\email{akio.kawasaki@aist.go.jp}
\affiliation{National Metrology Institute of Japan (NMIJ), National Institute of Advanced Industrial Science and Technology (AIST), 1-1-1 Umezono, Tsukuba, Ibaraki 305-8563, Japan}

\author{Shintaro Nagase}
\affiliation{National Metrology Institute of Japan (NMIJ), National Institute of Advanced Industrial Science and Technology (AIST), 1-1-1 Umezono, Tsukuba, Ibaraki 305-8563, Japan}

\author{Takumi Kobayashi}
\affiliation{National Metrology Institute of Japan (NMIJ), National Institute of Advanced Industrial Science and Technology (AIST), 1-1-1 Umezono, Tsukuba, Ibaraki 305-8563, Japan}

\author{Akiko Nishiyama}
\affiliation{National Metrology Institute of Japan (NMIJ), National Institute of Advanced Industrial Science and Technology (AIST), 1-1-1 Umezono, Tsukuba, Ibaraki 305-8563, Japan}

\author{Takehiko Tanabe}
\affiliation{National Metrology Institute of Japan (NMIJ), National Institute of Advanced Industrial Science and Technology (AIST), 1-1-1 Umezono, Tsukuba, Ibaraki 305-8563, Japan}

\author{Masami Yasuda}
\affiliation{National Metrology Institute of Japan (NMIJ), National Institute of Advanced Industrial Science and Technology (AIST), 1-1-1 Umezono, Tsukuba, Ibaraki 305-8563, Japan}

%\date{June 2021}

\begin{abstract}
Precision spectroscopy is applied to various fundamental physics searches. One of the transitions useful for such applications is the $4f^{14}6s^{2}~^1S_0- 4f^{13}5d6s^{2}(J=2)$ transition at 431 nm in neutral ytterbium (Yb), where an inner-shell electron in an $f$ orbital is excited. Precision spectroscopy of the $4f^{14}6s^{2}~^1S_0- 4f^{13}5d6s^{2}(J=2)$ transition in $^{171}$Yb atoms trapped in a one-dimensional optical lattice is performed. A magic frequency for this transition to the $m_F=\pm1/2$ states in the $F=3/2$ hyperfine level is measured to be 375 968.53(60) GHz. The absolute frequency for the $F=3/2$ hyperfine level is determined to be $695~171~054~857~056.9\pm 7.2({\rm stat}) \pm 25.6({\rm syst})$ Hz by measuring its frequency ratio to a strontium-87 optical lattice clock. Even more accurate spectroscopy allows a search for variation of the fine structure constant and some other fundamental physics searches.  
\end{abstract}

\maketitle

%\section{Introduction}
Advances in precision spectroscopy have paved the way for their use as optical clocks. These optical clocks currently have fractional uncertainty as small as $10^{-18}$ or less \cite{RevModPhys.87.637,NatCommun.6.6896,Nature.564.673,Metrologia.56.065004,PhysRevLett.133.023401,PhysRevLett.116.063001,PhysRevLett.123.033201,Metrologia.61.045001,PhysRevLett.134.023201,PhysRevApplied.17.034041,PhysRevLett.135.033201,PhysRevLett.136.053202,PhysRevApplied.24.044082,Nature.658.60,2603.23446,Metrologia.62.035007,Metrologia.63.025002,Metrologia.63.065002}. The initial advancement occurred in the spectroscopy of ions, and once the idea of a magic wavelength was proposed \cite{FreqStdMetrol.323,PhysRevLett.91.173005} and implemented \cite{Nature.435.321}, optical lattice clocks interrogating neutral atoms also gained competitive performance. These extremely high-accuracy clocks can be utilized not only for precise timekeeping but also for other purposes such as characterization of many body physics \cite{PhysRevA.96.032711,NewJPhys.18.103009}, quantum information processing \cite{NPJQuantumInformation.10.106,PhysRevX.14.041062}, and fundamental physics searches \cite{ApplPhysRev.12.041331,RevModPhys.90.025008,PhysRevLett.130.253001, PhysRevLett.134.233002,2601.08487}. 

A substantial portion of searches for fundamental physics using precision spectroscopy have so far been performed as byproducts of very accurate clocks. For example, searches for the time variation of fundamental constants and ultralight dark matter coupling to them are performed by comparing transition frequencies of multiple optical clocks \cite{PhysRevLett.130.253001,Nature.591.564,PhysRevLett.129.241301,PhysRevLett.117.061301}. On the one hand, some optical clocks have relatively high sensitivity to such variations of fundamental constants. On the other hand, many other narrow-linewidth transitions have been theoretically proposed to be useful for fundamental physics searches, including those in highly charged ions \cite{PhysRevLett.105.120801,RevModPhys.90.045005} and nuclear clocks \cite{EurophysLett.61.181,NatRevPhys.3.238,ApplPhysRev.12.041331}. 

One of the transitions in neutral atoms for which established methods of trapping and cooling already exist is the $4f^{14}6s^{2}~^1S_0- 4f^{13}5d6s^{2}(J=2)$ transition at 431 nm in ytterbium (Yb). The $4f^{13}5d6s^{2}(J=2)$ state was theoretically predicted to be highly sensitive to the variation of the fine structure constant \cite{PhysRevA.98.022501,PhysRevLett.120.173001,PhysRevA.107.053111}. 
An advantage of a transition in a neutral atom is the capability of interrogating many atoms simultaneously, resulting in small quantum projection noise \cite{PhysRevA.47.3554} and thus high stability at a fixed amount of time. This can potentially more than compensate for smaller sensitivity to the variation of the fine structure constant compared with the octupole transition in a Yb$^+$ ion \cite{PhysRevA.77.012515}, which is used to obtain the best constraint on the variation of the fine structure constant \cite{PhysRevLett.130.253001}, because typically a single ion is interrogated in an ion clock. Also, the transition is predicted to be useful for searches for a new force between an electron and a neutron and violation of Lorentz invariance. 

Experimentally, the transition was observed for the first time in 2023 \cite{PhysRevA.107.L060801,PhysRevLett.130.153402}. Since then, transition frequency measurements with higher accuracy \cite{ApplPhysLett.126.031101,2601.12862} and applications of this transition to fundamental physics searches \cite{PhysRevA.109.062806,NatPhoton.20.504} have been performed, along with spectroscopy of the same excited state from the $6s6p~^3P_0$ state \cite{PhysRevX.14.011023}. The transition is still under investigation, as a recent report on repumping paths \cite{ApplPhysLett.129.024001} shows, and its characterization is not as accurate as that of transitions used for state-of-the-art optical clocks. Particularly, although the isotope shifts \cite{NatPhoton.20.504} and an absolute frequency \cite{2601.12862} for even-mass isotopes have been characterized down to the $\mathcal{O}(1)$ Hz level, accurate characterizations for odd-mass isotopes have not been reported yet. Odd-mass isotopes are advantageous because of a small collisional shift in an optical lattice. Also, nonzero nuclear spin in odd-mass isotopes can provide information on nuclei, e.g., the nuclear magnetic octupole moment \cite{PhysRevLett.136.023001}. 

In this report, precision spectroscopy of the $4f^{14}6s^{2}~^1S_0- 4f^{13}5d6s^{2}(J=2)$ transition at 431 nm in $^{171}$Yb atoms trapped in an optical lattice is described. An absolute frequency for the $F=3/2$ hyperfine level is determined with an uncertainty of 27 Hz, using a strontium-87 ($^{87}$Sr) optical lattice clock as a frequency reference, along with a precise determination of a magic frequency. This paves the way for an optical lattice clock based on the 431 nm transition to search for variations of fundamental constants.

\begin{figure}[!tb]
    \includegraphics[width=0.9\columnwidth]{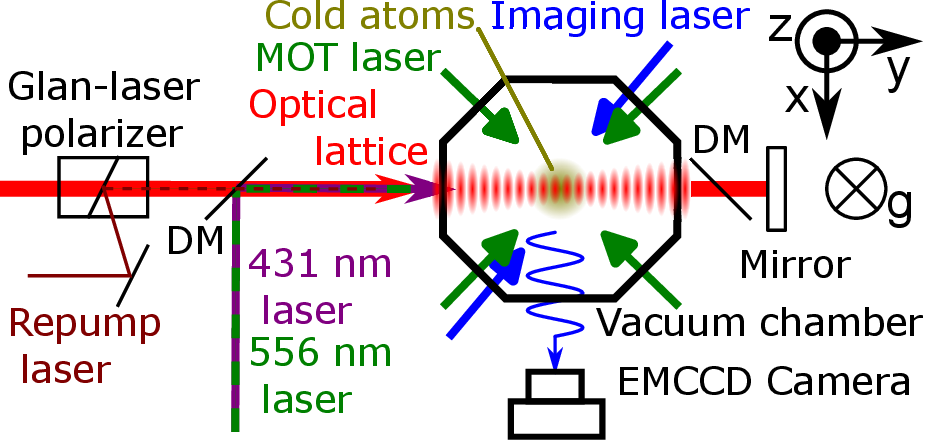}
    \caption{Experimental setup: the laser beam for the optical lattice and the 431 and 556 nm probe beams are overlapped using a dichroic mirror (DM). Another DM is located between the vacuum chamber and the retroreflecting mirror to direct the 431 and 556 nm light to a beam dump. $g$: the direction of gravity. }
    \label{FigExpSetup}
\end{figure}

%\section{experimental Setup}
The main part of the experiment has the same setup as in previous reports \cite{PhysRevA.107.L060801,PhysRevA.109.062806}, which was originally built for an optical lattice clock using the $6s^2~^1S_0\rightarrow 6s6p~^3P_0$ transition in neutral Yb \cite{APEX.2.072501,APEX.5.102401}. The main difference from Refs. \cite{PhysRevA.107.L060801,PhysRevA.109.062806} is the addition of an optical lattice and a repump laser. A one-dimensional optical lattice is formed by 797 nm light with a typical power of 390 mW and a waist size of 26 $\mu$m. The polarization is along the $x$ axis, and the optical lattice is along the $y$ axis, with gravity acting in the $-z$ direction, as shown in Fig. \ref{FigExpSetup}. 

To repump the atoms in the $4f^{13}5d6s^{2}(J=2)$ state to the ground state, 833 nm light resonant with the $4f^{13}5d6s^{2}(J=2)-4f^{13}(2F^{\circ}_{7/2})6s6p_{3/2}(J=2)$ transition is used, as Fig. \ref{FigEnergyLevel} shows (see Supplemental Materials (SM) for more details). Pumping to a $J=2$ state prevents decay to the metastable $6s6p~^3P_0$ state, which is expected to increase the repump efficiency, defined as the fraction of atoms in the excited state transferred to the ground state by the repump pulse. However, the experimentally measured efficiency is 32\%. This potentially means that some J=3 states with lower energy than the $4f^{13}(^2F^{\circ}_{7/2})6s^226p_{3/2}(J=2)$ state can be metastable, like some metastable states recently observed in Yb$^+$ ions \cite{PhysRevLett.137.053002,2609.09523}, particularly if adding another repump laser for the $6s6p~^3P_2$ state does not improve the efficiency. 

\begin{figure}[!tb]
    \includegraphics[width=1\columnwidth]{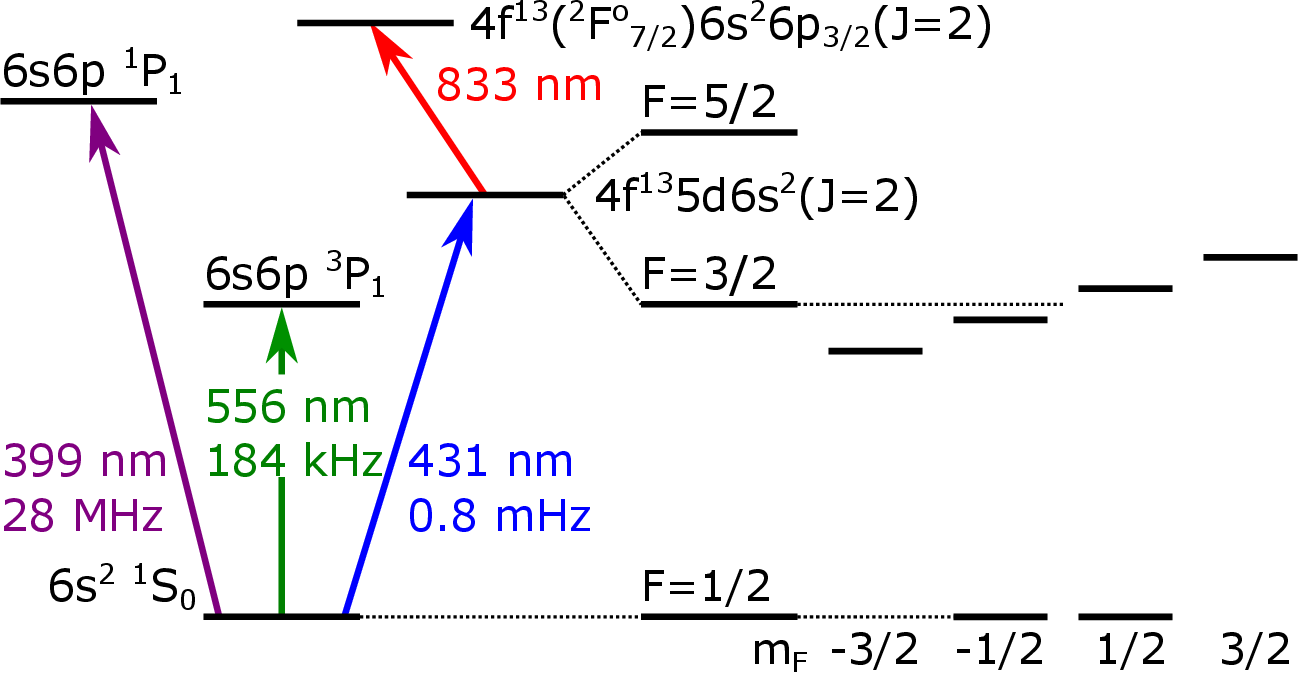}
    \caption{Energy levels in a neutral $^{171}$Yb atom relevant to precision spectroscopy of the $6s^{2}~^1S_0-4f^{13}5d6s^{2}(J=2)$ transition. The numbers in nm and Hz are the wavelengths and the linewidths of the transitions, respectively. The middle column shows the hyperfine structure of the ground and excited states. The rightmost column shows the hyperfine sublevels for the ground state and the $F=3/2$ hyperfine level in the $4f^{13}5d6s^{2}(J=2)$ state.}
    \label{FigEnergyLevel}
\end{figure}

\begin{figure}[!tb]
    \includegraphics[width=1\columnwidth]{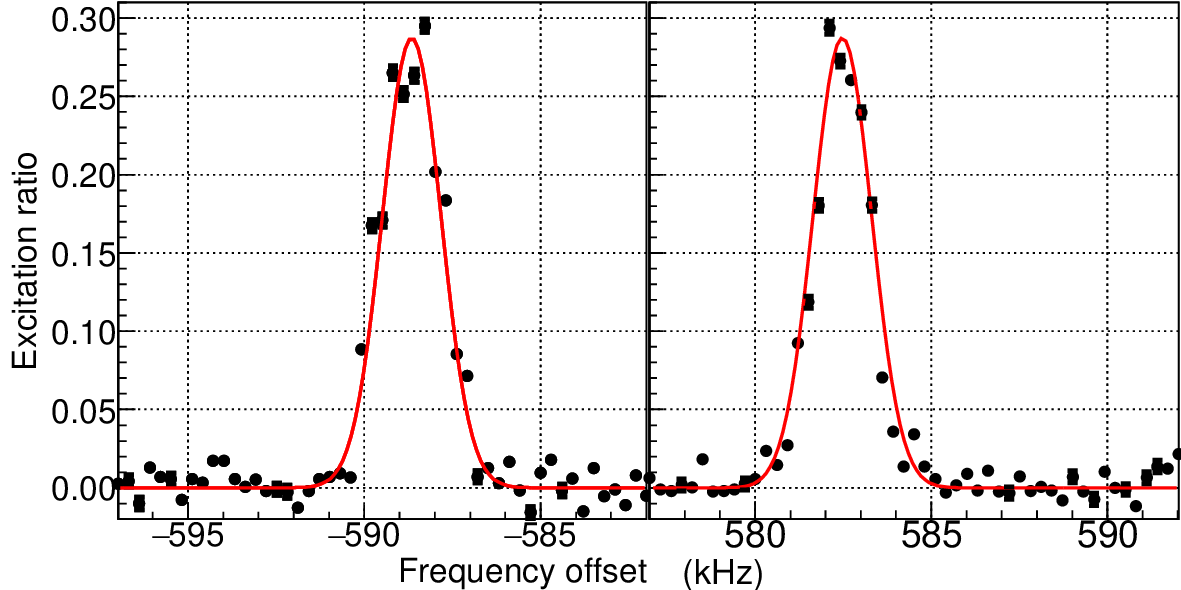}
    \caption{A typical spectrum of the $6s^{2}~^1S_0-4f^{13}5d6s^{2}(J=2)$ transition. The red curve is a Gaussian fit. The fitted linewidth is 828(5) Hz. }
    \label{FigSpectrum}
\end{figure}

To obtain a spectrum, $\sim2.5\times10^3$ $^{171}$Yb atoms are prepared in an optical lattice, and the population is optically pumped to one of the $m_F=\pm 1/2$ states in the ground state using the 556 nm probe light (See SM for more details). A 10-ms-long pulse of 431 nm light, whose power is 0.5 mW and whose waist size at atom location is 0.55 mm, is applied to atoms to excite them to the $4f^{13}5d6s^{2}(J=2)$ state. The excitation ratio is measured through fluorescence imaging using the 399 nm imaging laser. An example spectrum is shown in Fig. \ref{FigSpectrum}. A typical linewidth and excitation ratio are around 800 Hz and at most 30\%, respectively, which require further investigation to improve in future operation. Nevertheless, with this single-shot spectrum, the average frequency of two peaks corresponding to the $m_F=\pm1/2$ states or $m_F=\pm3/2$ states can be determined with a statistical uncertainty on the order of 10 Hz. This average frequency is the Zeeman-shift-free transition frequency for the $6s^{2}~^1S_0-4f^{13}5d6s^{2}(J=2)$ transition, and in the following discussion, all transition frequencies mentioned are this average frequency of two peaks.

%\section{Systematic Uncertainties}
%\subsection{Magic wavelength and lattice AC Stark shift}
To determine a magic frequency for the $6s^{2}~^1S_0-4f^{13}5d6s^{2}(J=2)$ transition, the differential polarizability is evaluated. Nonzero $F$ induces $m_F$ dependent terms in the polarizability $\alpha_{n F m_F}(\omega)$ as follows.
\begin{eqnarray}
\alpha_{n F m_F}(\omega) = \alpha_F^{\rm S}(\omega) + (\hat{k}\cdot\hat{B})\, \mathcal{A}\, \frac{m_F}{2F}\, \alpha_F^{\rm V}(\omega) \nonumber \\ 
+ \frac{1}{2} \left( 3|\hat{\epsilon}\cdot\hat{B}|^2 - 1 \right) \frac{3m_F^2-F(F+1)} {F(2F-1)} \alpha_F^{\rm T}(\omega),  
\end{eqnarray}
where $n$ specifies an orbital, $\bm{F}=\bm{J}+\bm{I}$ where $\bm{J}$ and $\bm{I}$ are the total electronic angular momentum and nuclear spin, $m_F$ is the $z$ component of $F$, $\hat{k}$ and $\hat{B}$ are the unit vectors along the wave vector and the magnetic field, respectively, $\mathcal{A}$ is $\pm1$ and $0$ for $\sigma^{\pm}$ and linear polarization, respectively, $\hat{\epsilon}$ is the polarization of the light, and $\alpha_F^{\rm S}(\omega)$, $\alpha_F^{\rm V}(\omega)$, and $\alpha_F^{\rm T}(\omega)$ are the scalar, vector, and tensor polarizabilities, respectively. In the configuration used in this paper, the differential polarizability $\Delta\alpha$ is described as 
\[ 
\begin{aligned} \Delta\alpha_{m_F}(\omega) &= \Delta\alpha^{\rm S}(\omega) -\frac{1}{2} \left( m_F^2-\frac{5}{4} \right) \Delta\alpha^{\rm T}(\omega) \\[6pt] 
&= \Delta\alpha^{\rm S}(\omega) \begin{cases} +\Delta\dfrac{1}{2}\alpha^{\rm T}(\omega), & (m_F=\pm 1/2) \\[4pt] 
-\Delta\dfrac{1}{2}\alpha^{\rm T}(\omega), 
& (m_F=\pm 3/2) \end{cases} \end{aligned}.
\]
Here, subscript $nF$ is omitted, as only the $F=3/2$ hyperfine level in the $4f^{13}5d6s^{2}(J=2)$ state is considered in the following discussion. The equation shows that $\Delta\alpha_F^{\rm S}(\omega)$ and $\Delta\alpha_F^{\rm T}(\omega)$ can be calculated from the center frequencies for $m_F=3/2$ and $1/2$ states as well. 

\begin{figure}
    \subfloat{\includegraphics[width=0.5\textwidth]{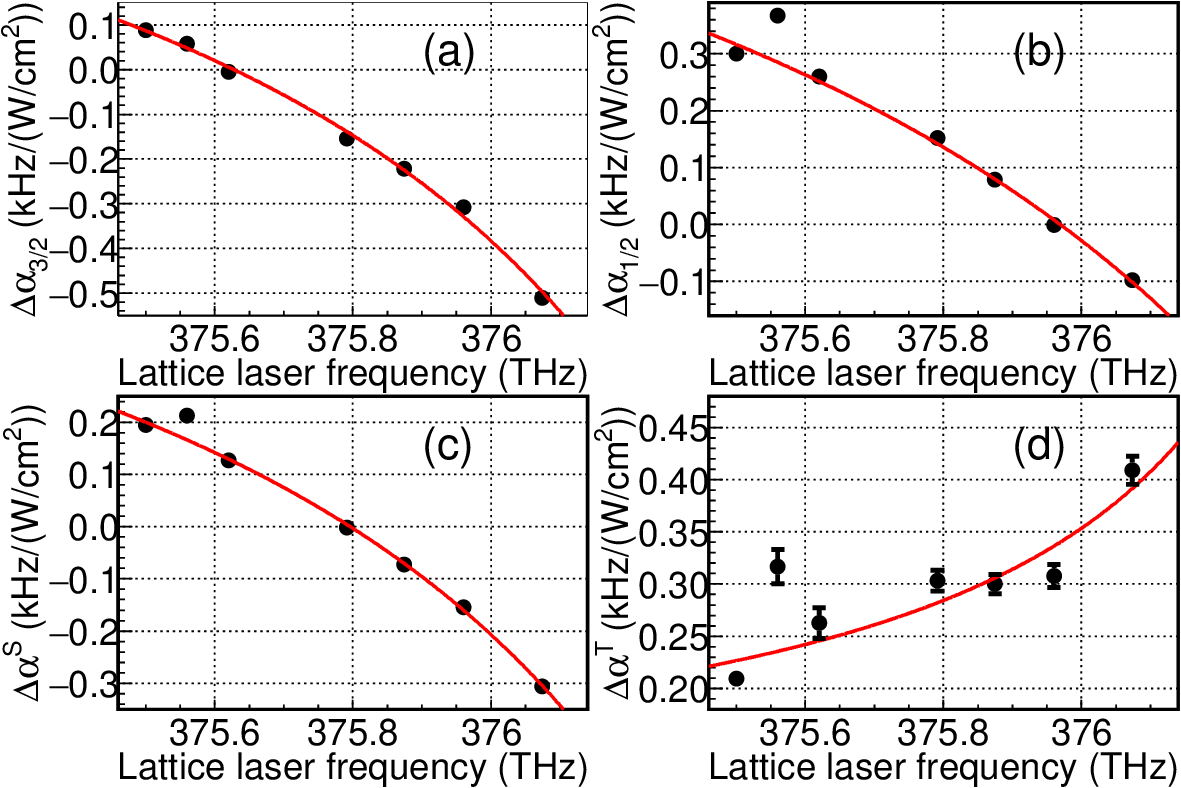}} 
\\
    \subfloat{\includegraphics[width=0.33\textwidth]{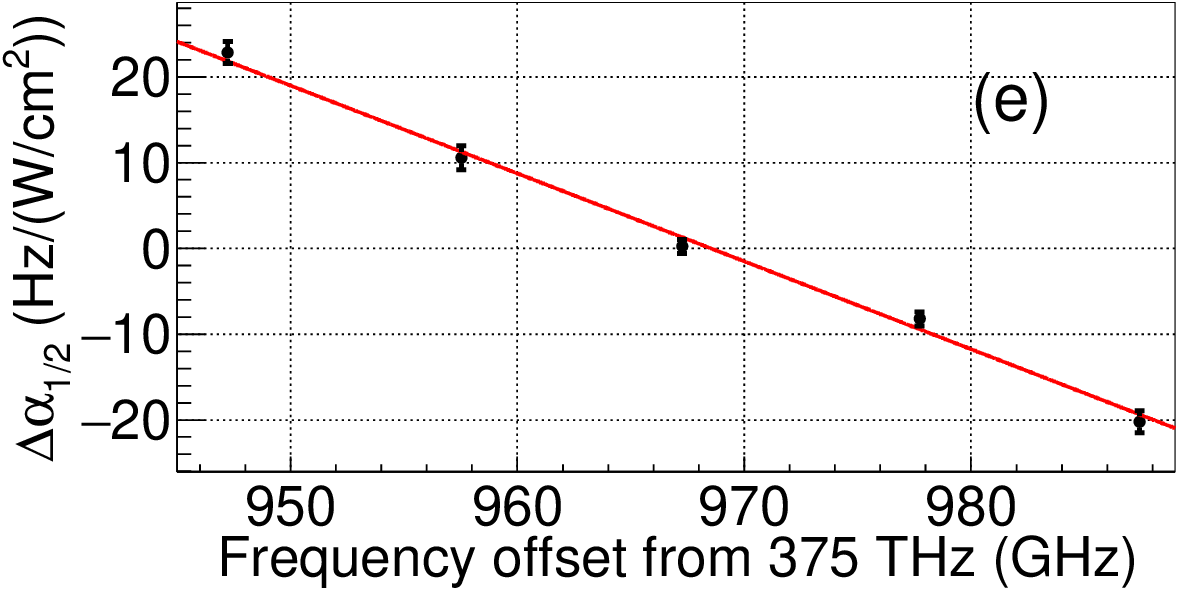}} 
   \caption{Differential polarizability for the $6s^{2}~^1S_0-4f^{13}5d6s^{2}(J=2)$ transition when the frequency of the optical lattice laser is scanned: (a) and (b) are coarse measurements of $\Delta \alpha _{3/2}$ and $\Delta \alpha _{1/2}$, respectively. (c) and (d) are $\Delta \alpha^{\rm S}$ and $\Delta \alpha^{\rm T}$ calculated from (a) and (b). (e) is a precise measurement of $\Delta \alpha _{1/2}$. The black dots are experimental data and the red curves are the best-fit curves, obtained using the dispersive function $\Delta \alpha=p_2+p_0 \omega /(\omega^2-p_1^2)$ in (a), (b), (c), and (d) and a line function in (e).}
    \label{FigMagic}
\end{figure}

To evaluate $\Delta \alpha$, transition frequency shifts due to the changes in the lattice depth are measured. Fig. \ref{FigMagic} shows the results of coarse measurements. The zero points for the $m_F=3/2$ and $1/2$ states are different, as shown in Table \ref{TableMagicFreq}. A more precise measurement of a magic frequency is performed only for the $m_F=\pm1/2$ states, mainly because these peaks had narrower linewidths than those of the $m_F=\pm3/2$ states. The result shown in Fig. \ref{FigMagic}(e) determines the magic frequency to be 375 968.53(60) GHz, corresponding to 797.3871(13) nm. The value is different from those in previous reports \cite{PhysRevLett.130.153402,ApplPhysLett.126.031101,2601.12862} because those values are based on their specific configurations and isotopes. To estimate the overall frequency uncertainty at the magic wavelength, an additional measurement of the frequency shift induced by a change in the lattice power at 375 968.53 GHz is performed. With this and typical a lattice power of 390 mW, the systematic shift induced by the lattice AC Stark shift is determined to be $-1.9(19.8)$ Hz.

\begin{table}[!t]
\centering
	\caption{Magic frequency for various differential polarizabilities.}
	\label{TableMagicFreq}	
\begin{tabular}{cl} 
\hline
Polarizability	& Magic frequency (THz)\\
\hline
$\Delta\alpha_{3/2}$	& 375.63(30)	 \\ 
$\Delta\alpha_{1/2}$	& 375.968 53(60) \\ 
$\Delta \alpha^{\rm S}$		& 375.80(18)	 \\ 
$\Delta \alpha^{\rm T}$		& 367(17)	 \\ 
\hline
\end{tabular}
\end{table}

\begin{figure*}
  \subfloat{\includegraphics[width=0.32\textwidth]{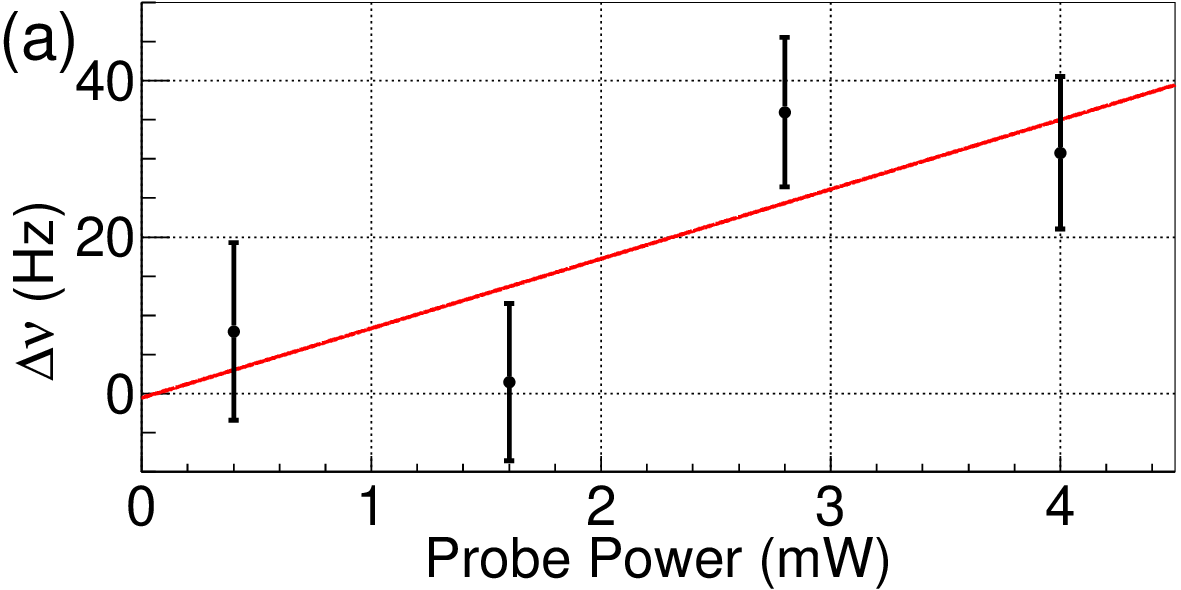}} 
    \subfloat{\includegraphics[width=0.32\textwidth]{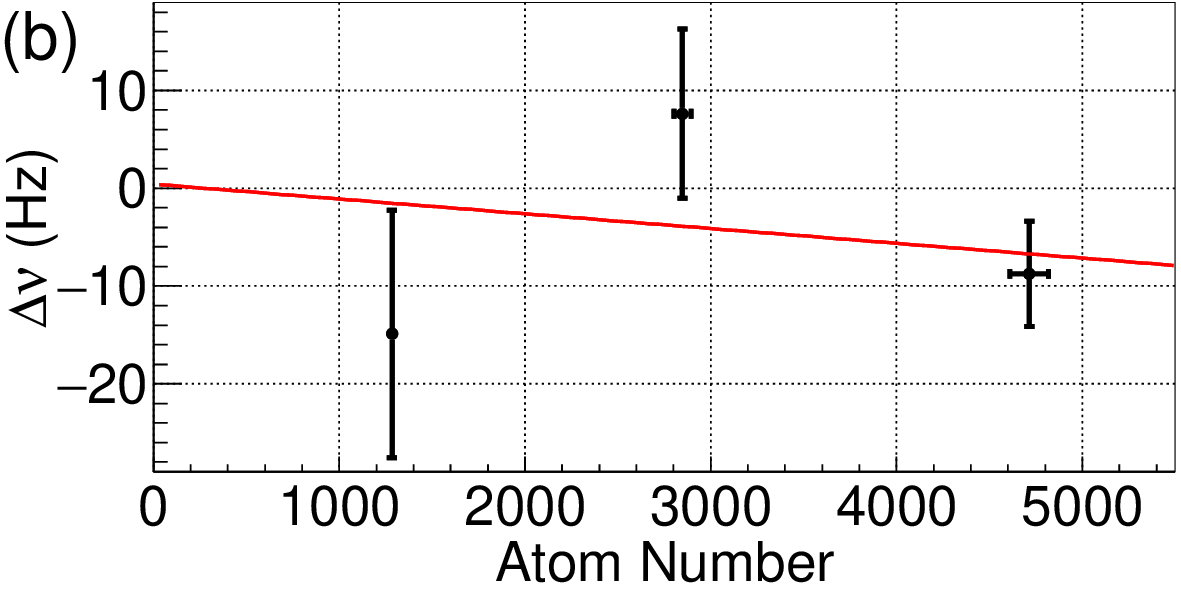}} 
       \subfloat{\includegraphics[width=0.32\textwidth]{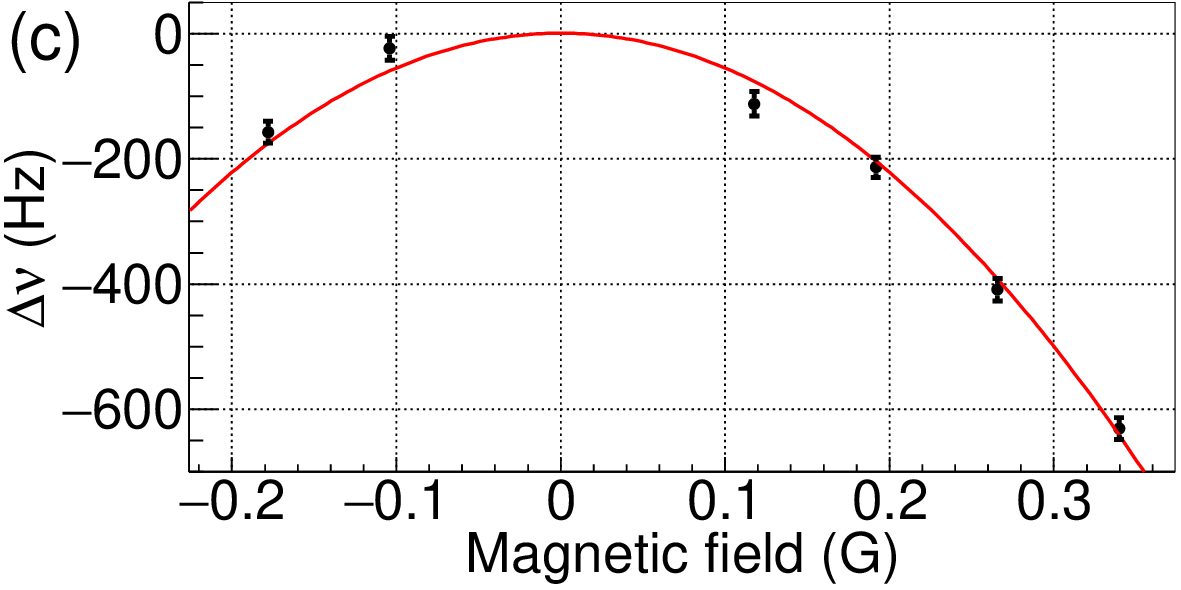}} 
   \caption{Characterization of systematic uncertainties: frequency shifts $\Delta \nu$ of the average resonant frequency for the $m_F=\pm 1/2$ states are plotted when (a) the power of the 431 nm probe light (b) the number of atoms in the optical lattice, and (c) the bias magnetic field in the $y$ direction are varied. }
    \label{FigSystematic}
\end{figure*}

%\subsection{Probe AC Stark shift}
To estimate the amount of AC Stark shift induced by the 431 nm probe beam, transition frequency shifts are measured for different 431 nm probe beam powers. Figure \ref{FigSystematic}(a) shows that the shift coefficient is $8.89 \pm 5.02$ Hz/mW. The systematic shift for the absolute frequency measurement is $4.4 \pm 2.5$ Hz.

%\subsection{Collisional shift}
The collisional shift is estimated from shifts in the resonant frequency for different atom numbers in the optical lattice. To change the atom number without affecting atom temperature and other parameters related to the cooling stage, the power of the Zeeman slower beam is varied. The result of the measurement is shown in Fig. \ref{FigSystematic}(b). The obtained collisional shift coefficient is -0.00151(614) Hz/atom, resulting in $-3.7\pm 15.1$ Hz for the average atom number in the absolute frequency measurement. 

%\subsection{Second order Zeeman shift}
The hyperfine structure in $^{171}$Yb induces a substantially large quadratic Zeeman shift  than even-mass isotopes, for which the value is theoretically predicted to be -4.3 Hz/G$^2$ \cite{PhysRevA.98.022501}. Because the $F=5/2$ hyperfine level is substantially closer to the $F=3/2$ hyperfine level than other relevant energy levels are, the shift for $^{171}$Yb can be calculated with the following equation derived from second-order perturbation theory.
\[ \Delta E = -\frac{12\mu_B^2 B^2}{125\hbar^2 A_H} \left(g_J-g_I'\right)^2 \]
With $A_H=1123.354(13)$ kHz \cite{PhysRevA.107.L060801}, $g_J=1.4194(72)$ (see SM for details of its measurement), and $g_I'=-0.0005362(4)$, the theoretical prediction of the shift is 337.5(3.4) Hz/G$^2$. Experimentally, it is determined from the quadratic coefficient by fitting the transition frequency shifts of the $m_F=\pm1/2$ states as a function of the bias magnetic field. At small bias magnetic fields, the orientation of the overall magnetic field can deviate from the $y$ axis due to stray magnetic fields, which causes the tensor AC Stark shift to contribute to the measured quantity. To avoid this effect, the data closest to zero magnetic field are not used in the quadratic fit. Note that data close to the zero magnetic field are used to estimate the bias-coil current required to produce zero total magnetic field, using the first-order Zeeman shift. The obtained experimental value is 352(14) Hz/G$^2$, as shown in Fig. \ref{FigSystematic}(c), which is reasonably close to the theoretical value.

%\subsection{Blackbody radiation shift}
The blackbody radiation (BBR) shift is estimated using $\Delta\alpha_{1/2}(0)$ and the ambient temperature. For a given temperature $T$, the lowest-order estimate of the BBR shift $\Delta\nu_{\mathrm{BBR}}$ is \cite{PhysRevLett.113.260801}
\begin{equation}
\Delta\nu_{\mathrm{BBR}} = -\frac{1}{2} \frac{\Delta\alpha_{1/2}(0)}{h} \left\langle E^2 \right\rangle_T \left[1 + \eta_{\mathrm{clock}}(T)\right],
\end{equation}
where $h$ is the Planck constant and $\left\langle E^2 \right\rangle_T$ is the mean-squared electric field generated by BBR at temperature $T$. The $\eta_{\mathrm{clock}}$ term, which is a small correction involving terms quadratic and quartic in $T$, is ignored in this analysis. The temperature of the vacuum chamber measured by two Pt100 thermometers attached to the outer wall is in the range between 23 $^{\circ}$C and 25.5 $^{\circ}$C. Using the experimentally reported value $\Delta\alpha_{1/2}(0)=-2.10(4)$ kHz/(kV/cm)$^2$ \cite{2601.12862}, $0.0707(13)< \Delta\nu_{\mathrm{BBR}} <0.0719(14)$ Hz, which is negligible compared to other major systematic shifts. 
Other systematic shifts are also negligible compared to the major systematic uncertainties such as the lattice AC Stark shift and the collisional shift. (see SM for details). 

\begin{table}[!t]
\centering
	\caption{Uncertainty budget for the absolute frequency measurement}
	\label{TableUncertaintyBudget}	
\begin{tabular}{ccc} 
\hline
Effect					& Shift (Hz)	& Uncertainty (Hz)	\\
\hline
Lattice AC Stark		& -1.9			& 19.8	\\
Probe AC Stark			& 4.4			& 2.5	\\
Collisional				& -3.8			& 15.3	\\
Second order Zeeman		& -82.8			& 4.6	\\
Other shifts			& $<0.1$		& $<0.1$	\\
\hline
Subtotal				& -84.1			& 25.6	\\
Statistical				&				& 7.2	\\
\hline
Total					& 				& 26.5	\\

\hline
\end{tabular}
\end{table}

An absolute frequency measurement for the $6s^{2}~^1S_0-4f^{13}5d6s^{2}(J=2)$ transition is performed for the $F=3/2$ hyperfine level in the $4f^{13}5d6s^{2}(J=2)$ state, using the average of the peak positions for the $m_F=\pm 1/2$ sublevels. An 0.0475 mT bias magnetic field is applied along the $y$ axis to separate the magnetic sublevels and to define the quantization axis. Tens of spectra are obtained each day, and data are obtained on five different days. Major systematic uncertainties are treated in two different ways. Because the lattice laser power and probe laser power are the same for all spectra, the systematic shift is corrected for after obtaining the overall weighted average. Because the atom number and the magnetic field undergo shot-to-shot fluctuations, the collisional shift and the quadratic Zeeman shift differ for each spectrum. To take account of this effect, the systematic uncertainty in the final absolute frequency is calculated using a covariance matrix (see SM for details).

As a frequency reference for determining the absolute frequency, a Sr optical lattice clock is operated simultaneously. The current performance is essentially the same as that in the previous report \cite{Metrologia.58.015008}, except that the BBR shift is reduced to $-2.1376(48)$ Hz due to an upgrade to the water cooling system for a large coil to generate a quadrupole magnetic field. The frequency of the 431 nm laser is referenced to the Sr clock transition (see SM for Details), and the recommended frequency of $^{87}$Sr as a secondary representation of the second \cite{BIPMFreq} is employed to calculate the absolute frequency of the $6s^{2}~^1S_0-4f^{13}5d6s^{2}(J=2)$ transition.

%\subsection{Gravitational redshift}
The gravitational redshift needs to be considered between the Yb system and the Sr system used as a frequency reference, which are in the same room. The height difference between the Yb and Sr atoms is measured to be 5.4 cm, with a conservatively estimated uncertainty of $\pm 1$ cm. This corresponds to a fractional shift of $5.9(1.1) \times 10^{-18}$, which is negligible compared to other major systematic shifts. 

\begin{figure}[!tb]
    \includegraphics[width=1\columnwidth]{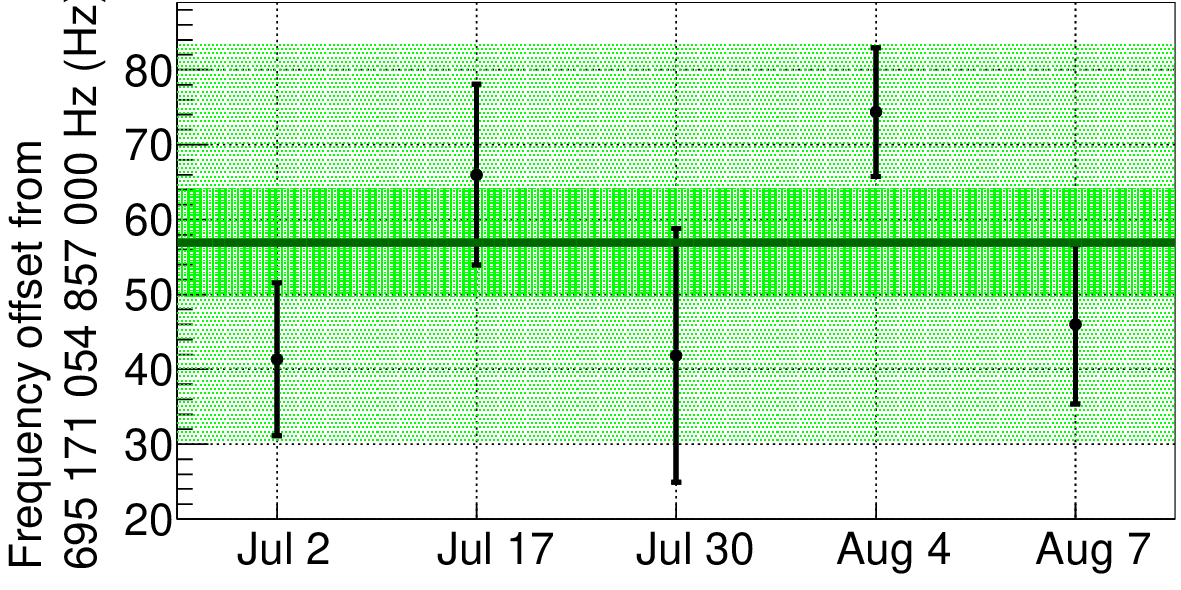}
    \caption{Absolute frequency measurement of the $6s^{2}~^1S_0-4f^{13}5d6s^{2}(J=2)$ transition: green line is the average of five points weighted by the statistical uncertainty. $\chi^2/{\rm ndf}=2.31$. Error bars are not inflated with $\sqrt{\chi^2/{\rm ndf}}$. The thick green band is the statistical uncertainty on the average, which is expanded with $\sqrt{\chi^2/{\rm ndf}}$ from the uncertainty of the fit. The light green band is the total uncertainty including the systematic uncertainties. Obtained average is $56.9 \pm 7.2 {\rm (stat)} \pm 25.6 {\rm (syst)}$ Hz. }
    \label{FigAbsFreq}
\end{figure}

%\section{Absolute frequency}
The resulting absolute frequency data are shown in Fig. \ref{FigAbsFreq}. The plot includes all systematic shifts. The weighted average of these five data points is $695\allowbreak\ 171\allowbreak\ 054\allowbreak\ 857\allowbreak\ 056.9 \pm 7.2 {\rm (stat)} \pm 25.6 {\rm (syst)}$ Hz, with the sources of systematic uncertainties summarized in Table \ref{TableUncertaintyBudget}. The overall uncertainty of 26.5 Hz corresponds to a fractional uncertainty of $3.81 \times 10^{-14}$. The measured absolute frequency is consistent with our previous report \cite{PhysRevA.107.L060801}, with a reduction in uncertainty by a factor of more than 300, and shows good agreement with another previous report \cite{ApplPhysLett.126.031101}. 
%The consistency with the Appl Phys. Lett. is already confirmed as of 10/28. 

The uncertainty is dominated by a few systematic uncertainties that are experimentally measured. These uncertainties are mainly limited by the linewidth of the resonant peak, which needs to be reduced to improve the accuracy of the absolute frequency measurement further. There are a few possible reasons for the broad linewidth. The first possibility is the relatively hot atoms trapped in a horizontal optical lattice. If this is the case, implementing a vertical optical lattice and sideband cooling for atoms in the lattice can narrow down the linewidth. Another potential explanation is a noise on the bias magnetic field, to which the $4f^{14}6s^{2}~^1S_0- 4f^{13} 5d6s^{2} (J=2)$  transition is more sensitive than the conventional $6s^2~^1S_0 \rightarrow 6s6p~^13P_0$ clock transition because of the nonzero electronic angular momentum at the excited state. With these improvements, an optical clock with the transition can be realized to perform various fundamental physics searches.

%\section{Conclusion}
To summarize, precision spectroscopy of the $4f^{14}6s^{2}~^1S_0- 4f^{13} 5d6s^{2} (J=2)$  transition in neutral $^{171}$Yb is performed. The obtained absolute frequency referenced to a Sr optical lattice clock is $695\allowbreak\ 171\allowbreak\ 054\allowbreak\ 857\allowbreak\ 056.9 \pm 7.2{\rm (stat)} \pm 25.6 {\rm (syst)}$ Hz. The current uncertainty is limited by systematic uncertainties that are measured experimentally. Technical improvements should allow even more precise spectroscopy, with which the laser can be locked to the transition to perform clock operation. This will open paths towards various fundamental physics searches using this transition with the state-of-the-art accuracy.

\begin{acknowledgments}
This work was supported by Japan Society for the Promotion of Science KAKENHI Grants No. JP22H01161, JP23K22512, JP26H00406, and Japan Science and Technology (JST) Agency FOREST Grant No. JPMJFR212S and JST-MIRAI Grant No. JPMJM118A1, and the JST Moonshot R \& D Program Grant Number JPMJMS2268. We are grateful to D. Akamatsu, K. Hosaka, H. Inaba, and S. Okubo for the development of the frequency comb and the stable laser at 1064 nm and D. Akamatsu for the development of the Sr optical lattice clock. 
\end{acknowledgments}

\bibliography{431Clock}

\end{document}

\title{Supplemental Materials: Spectroscopy of an inner-shell clock transition in ytterbium-171 with 27 Hz accuracy}
\author{Akio Kawasaki}
\email{akio.kawasaki@aist.go.jp}
\affiliation{National Metrology Institute of Japan (NMIJ), National Institute of Advanced Industrial Science and Technology (AIST), 1-1-1 Umezono, Tsukuba, Ibaraki 305-8563, Japan}

\author{Shintaro Nagase}
\affiliation{National Metrology Institute of Japan (NMIJ), National Institute of Advanced Industrial Science and Technology (AIST), 1-1-1 Umezono, Tsukuba, Ibaraki 305-8563, Japan}

\author{Takumi Kobayashi}
\affiliation{National Metrology Institute of Japan (NMIJ), National Institute of Advanced Industrial Science and Technology (AIST), 1-1-1 Umezono, Tsukuba, Ibaraki 305-8563, Japan}

\author{Akiko Nishiyama}
\affiliation{National Metrology Institute of Japan (NMIJ), National Institute of Advanced Industrial Science and Technology (AIST), 1-1-1 Umezono, Tsukuba, Ibaraki 305-8563, Japan}

\author{Takehiko Tanabe}
\affiliation{National Metrology Institute of Japan (NMIJ), National Institute of Advanced Industrial Science and Technology (AIST), 1-1-1 Umezono, Tsukuba, Ibaraki 305-8563, Japan}

\author{Masami Yasuda}
\affiliation{National Metrology Institute of Japan (NMIJ), National Institute of Advanced Industrial Science and Technology (AIST), 1-1-1 Umezono, Tsukuba, Ibaraki 305-8563, Japan}

%\date{June 2021}

\maketitle

\section{Typical experimental sequence}
In a typical experimental sequence, $2\times 10^5$ atoms are first trapped in a two-color magneto-optical trap (MOT) \cite{JPhysB.48.155302} formed with a 399 nm laser and a 556 nm laser. Turning down the quadrupole magnetic field and turning off the 399 nm laser transfers the atoms into the second-stage MOT formed with the 556 nm laser. To transfer atoms from the second-stage MOT to the optical lattice, the 556 nm laser is linearly red-detuned and its power is lowered simultaneously. The typical atom number in the optical lattice with 390 mW power is $2.5\times10^3$. After waiting for the quadrupole coil for the MOT to turn off, a pulse of 556 nm light optically pump the atoms in  the ground state to one of the $m_F=\pm1/2$ states. Note that the optical pumping direction is altered between positive and negative frequency detunings for the 431 nm laser from the resonant frequency in the absence of magnetic fields to enhance the excitation ratio. Then atoms are irradiated with 431 nm light for 10 ms, during which the frequency of the 431nm  laser is fixed at a specific value. After this, atoms remaining in the ground state are imaged with 399 nm light resonant to the $6s^2~^1S_0 \rightarrow 6s6p~^1P_1$ transition. The light scattered by the atoms are collected with an EMCCD camera. Finally, the excited-state polulation is pumped back to the ground state by a pulse of the 833 nm laser, and the same imaging is repeated, with a background image taken at the end.

To obtain a spectrum, this sequence is repeated with the frequency of the 431 nm laser shifted at each cycle. At each frequency, the excitation ratio is measured. One sequence for a single frequency data point requires 3 s, and overall measurement time required for a single spectrum is around 2.25 minutes. The spectrum is fitted with two Gaussian peaks, and the average frequency of these two peaks is regarded as the transition frequency free from the first-order Zeeman shift.

\section{Details of the optical lattice}
The 797 nm light for the optical lattice is emitted by a laser system consisting of an external-cavity diode laser (ECDL) and a tapered amplifier (TA). The power of the optical lattice is stabilized by a power servo, and its polarization is cleaned with a Glenn laser polarizer. Amplified spontaneous emission from the TA is filtered by a volume Bragg grating. The frequency of this laser is measured with a wavemeter (HighFinesse WS7-60). The frequency offset at 797 nm is expected to be on the order of 10 MHz, given that the offsets at 813 nm and 862 nm from the true values were 24 MHz and -30 MHz, respectively. This is less significant than the uncertainty of the magic frequency discussed in the main text.

\section{Details of the 833 nm repump laser}
The repump laser is an ECDL emitting 833 nm light. This laser is aligned to the atoms through the reject port of the Glen laser polarizer for the optical lattice. The frequency of this laser is not stabilized and is scanned over 32.5 MHz when the population of the $4f^{13}5d6s^{2}(J=2)$ state is pumped to the ground state to reach the resonance. Long-term drift is compensated for by manual frequency tuning based on the wavemeter reading. 

Two resonances are observed for the transition from the $4f^{13}5d6s^{2}(J=2)$ state to the $4f^{13}(2F^{\circ}_{7/2})6s6p_{3/2}(J=2)$ state at 360.006 35 THz and 360.007 01 THz. These corresponds to two hyperfine levels in the  $4f^{13}(2F^{\circ}_{7/2})6s6p_{3/2}(J=2)$ states. The amount of splitting is 0.66 GHz. The resonance at 360.007 01 THz is used for repumping. 

\section{Measurement of Land\'e's g factor}
The bias magnetic field is applied by three pairs of bias coils. The magnitude of magnetic field generated by the bias coils is calibrated using the $6s^2~^1S_0 \rightarrow 6s6p ^3P_1$ transition. After preparing atoms in the optical lattice without optical pumping, strong 556 nm probe light is applied to deplete atoms in the optical lattice when the transition is resonant. using the previously measured g factor of $g_J=1.49282$ for the $ 6s6p~^3P_1$ state and $g_I=0.491889(8)$ for the ground state of $^{171}$Yb, the bias magnetic field is calibrated. With this calibration, the amount of first-order Zeeman splitting for the $4f^{14}6s^{2}~^1S_0- 4f^{13}5d6s^{2}(J=2)$ transition is determined. This data provides $g_J=1.4194(72)$ for the $4f^{13}5d6s^{2}(J=2)$ state. This is consistent with our previous report \cite{PhysRevA.107.L060801} but has $6\sigma$ discrepancy with the value reported in Ref. \cite{PhysRevLett.130.153402}. 

\section{Minor systematic shifts}
Several other systematic shifts are considered for the state-of-the-art optical lattice clocks. Most of these shifts correspond to fractional uncertainties on the order of $10^{-17}$ or lower and are negligible compared to the total uncertainty in this report. Such systematic shifts include background gas collision \cite{Nature.564.673}, AOM phase chirp \cite{Nature.506.71}, traveling wave contamination\cite{NatPhoton.9.185},  and optical path length \cite{NewJPhys.16.073023}. Because no transverse cooling or sideband cooling is implemented in our current setup, the second-order Doppler shift needs to be estimated. The atom temperature in the lattice is conservatively estimated to be 30 $\mu$K, which is the same as the typical second-stage MOT temperature. At this atom temperature, the second-order Doppler shift is on the order of $10^{-18}$, which is negligible compared to other major systematic uncertainties. Line pulling, which is induced by the tail of a nearby resonance, is not applicable to this report. Two adjacent $m_F$ states in the excited state are well separated by the Zeeman shift. the 362 Hz splitting in the ground state induced by the bias magnetic field of 0.0475 mT, which can manifest because of potential incomplete optical pumping, is buried in the relatively broad linewidth of $\sim 800$ Hz. Tunnelling requires careful assessment for a horizontal optical lattice. Because the optical lattice is relatively deep, at around $133 E_R$, where $E_R$ is the recoil energy, the effect of tunneling of atoms to other sites is not significant \cite{PhysRevA.72.033409}. The servo error is not applicable to this report becayse the 431 nm probe laser is not locked to the transition.

\begin{figure}[tb]
    \includegraphics[width=1\columnwidth]{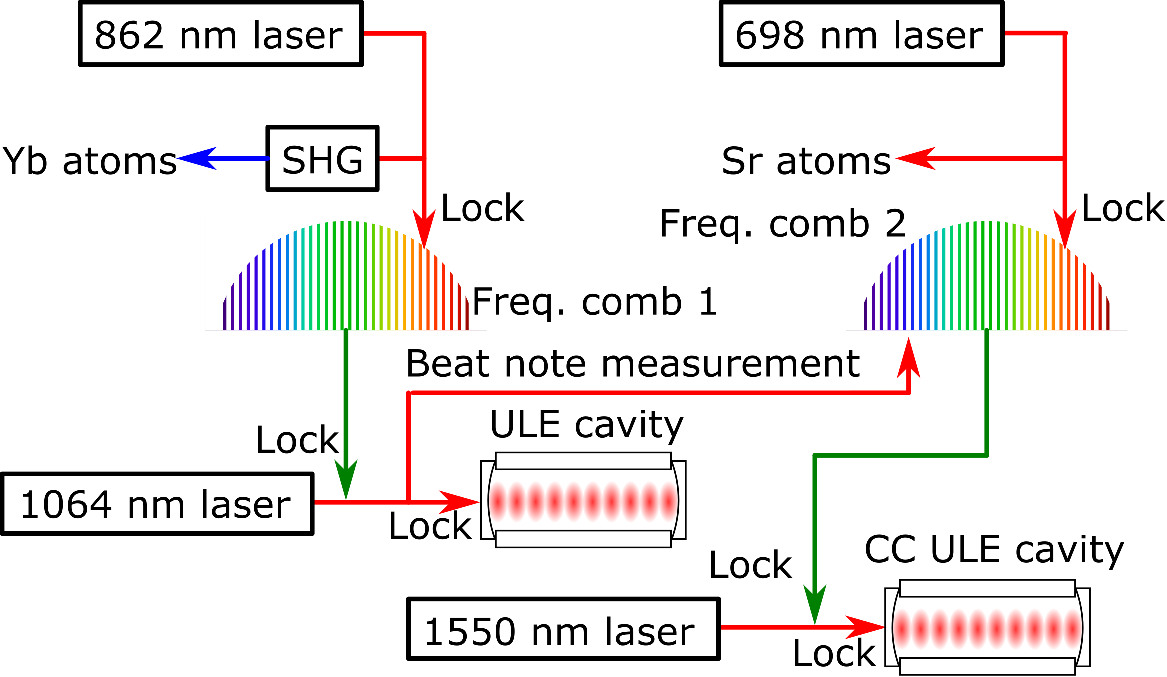}
    \caption{Schematic description of the frequency link between the 431 nm laser used for the Yb atom interrogation and the Sr clock system: for simplicity, AOMs for frequency shifting and stabilization and SHG crystals to lock clock lasers to frequency combs are not drawn. Freq. comb: frequency comb, CC: crystalline coating. }
    \label{FigFreqLink}
\end{figure}

\section{Calculation of overall collisional shift and quadratic Zeeman shift with Covariance Matrix}
As described in the main text, the uncertainties on the collisional shift and quadratic Zeeman shift fluctuate in each spectrum. This is because the underlying atom number and magnetic field fluctuate with a fixed amount of the proportionality constant with uncertainty, i.e., $\delta\Delta\nu_{{\rm col},i}=\sigma_{\rm col} N_i$ and $\delta\Delta\nu_{\rm 2ndZ}=\sigma_{{\rm 2ndZ}} B_i^2$, where $\delta\Delta\nu_{{\rm k},i}$ is the frequency shift uncertainty for the $i$th spectrum induced by ${\rm k}$, with col denoting the collisional shift and 2ndZ denoting the quadratic Zeeman shift, $\sigma_{\rm k}$ is the uncertainty of the proportionality constant for ${\rm k}$, $N$ is the atom number, and $B$ is the magnitude of the bias magnetic field. Note that the fractional uncertainty in $N$ and $B^2$ are substantially smaller than $\sigma_{\rm k}$. The covariance matrices $C_{{\rm col},ij}$ and $C_{{\rm 2ndZ},ij}$ for the collisional shift and quadratic Zeeman shift are calculated as 
\begin{align}
C_{{\rm col},ij} =& N_i N_j \sigma_{\rm col} ^2 \\
C_{{\rm 2ndZ},ij} =& B_i^2 B_j^2 \sigma_{\rm 2ndZ} ^2,
\end{align}
respectively. The resulting correlation coefficient $\rho_{ij}$ is 
\begin{equation}
\rho_{ij}=\frac{C_{ij}}{\sqrt{C_{ii}C_{jj}}}=1
\end{equation}
for both the collisional shift and quadratic Zeeman shift. This means the data are fully correlated with each other. The uncertainty $\delta\Delta\nu_{\rm k}$ for the average is
\begin{align}
(\delta<\Delta\nu_{\rm col}>)^2  =& <C_{{\rm col},ij}> = <N>^2\sigma_{\rm col}^2 \\
(\delta<\Delta\nu_{\rm 2ndZ}>)^2 =& <C_{{\rm 2ndZ},ij}> = <B^2>^2\sigma_{\rm 2ndZ}^2 
\end{align}
where $<...>$ denotes average.

\section{Details of frequency reference system for the 431 nm laser}
The relationship between the frequencies of the Yb and Sr optical lattice clock systems is shown in Fig. \ref{FigFreqLink}. Through frequency modulations by acousto-optic modulators (AOMs), the clock laser for the Sr optical lattice clock is phase-locked to a frequency comb stabilized to a crystalline-coating ULE cavity \cite{NishiyamaInPrep}, whereas the 431 nm laser is phase-locked to another frequency comb that is stabilized to an ordinary ULE cavity through a 1064 nm laser. The beat note between the frequency comb for the Sr optical lattice clock and the 1064 nm laser is recorded by a frequency counter so that the frequency of the 431 nm laser is referenced to the Sr clock transition. Please note that all rf frequencies are referenced to a physical realization of Coordinated Universal Time maintained by National Metrology Institute of Japan (UTC(NMIJ)).

\bibliography{431Clock}